\documentclass[a4paper, 10pt, twocolumn]{article} 
\usepackage[british]{babel}
\usepackage{microtype}
\usepackage{amsmath,amsfonts,amsthm}
\usepackage[svgnames,table]{xcolor}
\definecolor{GammaDarkGreen}{rgb}{0.113,0.278,0.2745}
\definecolor{GammaCharcoal}{rgb}{0.0706, 0.0706, 0.0706}
\definecolor{GammaRed}{HTML}{B71325}
\definecolor{GammaGreen}{HTML}{004846}
\usepackage{booktabs}
\usepackage{lastpage}
\usepackage{graphicx}
\usepackage{enumitem}
\setlist{leftmargin=*,itemsep=0.4ex,parsep=0ex,topsep=0.8ex,partopsep=0ex}
\setlist[itemize]{label=\color{GammaRed}$\triangleright$}
\usepackage{sectsty}
\chapterfont{\normalfont\Large\color{GammaRed}}
\sectionfont{\normalfont\Large\color{GammaRed}}
\subsectionfont{\normalfont\large\color{GammaCharcoal}}
\subsubsectionfont{\normalfont\normalsize\color{GammaGreen}}

\usepackage{subfig}

\usepackage{caption}
\DeclareCaptionLabelFormat{abbrevfig}{\color{GammaRed}Fig.\ #2}
\DeclareCaptionLabelFormat{abbrevtab}{\color{GammaRed}Tab.\ #2}
\usepackage[pdftex]{hyperref}
\pdftrailerid{}
\hypersetup{colorlinks=true,linkcolor=GammaDarkGreen,citecolor=GammaDarkGreen,filecolor=GammaDarkGreen,urlcolor=GammaDarkGreen}

\addto\extrasenglish{%
}

\usepackage{geometry}
\usepackage[utf8]{inputenc}
\usepackage[T1]{fontenc}
\IfFileExists{nimbusmononarrow.sty}{\usepackage{nimbusmononarrow}}{}
\usepackage{tgheros}
\usepackage{sansmath}
\usepackage{fancyhdr}
\usepackage{titling}

\newcommand{\authorstyle}[1]{{\large\color{GammaCharcoal}#1}}
\newcommand{\institution}[1]{{\footnotesize\itshape\color{GammaDarkGreen}#1\/}}

\pretitle{%
    \noindent
    \begin{minipage}[t]{0.63\textwidth}\vspace{20pt}
        \LARGE\color{GammaRed}
}

\posttitle{%
    \end{minipage}%
    \hfill
    \begin{minipage}[t]{0.33\textwidth}\vspace{-50pt}
        \raggedleft
        \includegraphics[width=\linewidth]{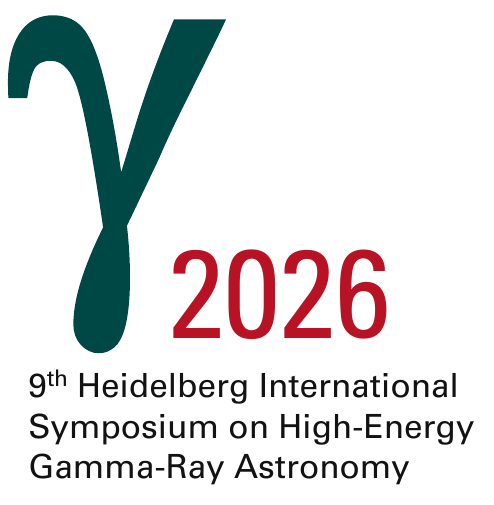}
    \end{minipage}%
}

\preauthor{\color{GammaDarkGreen}}
\postauthor{}
\predate{\begin{flushleft}\large\color{GammaRed}}
\postdate{\par\end{flushleft}}

\usepackage{lettrine}
\usepackage{xstring}
\newcommand{\initial}[1]{\lettrine[lines=2,findent=4pt,nindent=0pt]{\color{GammaRed}\emph{#1}}{}}
\newcommand{\lettrineabstract}[1]{\StrLeft{#1}{1}[\firstletter]\initial{\firstletter}\emph{{\StrGobbleLeft{#1}{1}}}}

\usepackage[backend=bibtex,style=numeric-comp,sorting=none,giveninits=true,citestyle=numeric]{biblatex}
\usepackage[autostyle=true]{csquotes}

\DeclareSourcemap{
  \maps[datatype=bibtex]{
    \map{
      \step[fieldsource=journal, match={The Astrophysical Journal Letters}, replace={ApJL}]
      \step[fieldsource=journal, match={The Astrophysical Journal Supplement Series}, replace={ApJS}]
      \step[fieldsource=journal, match={The Astrophysical Journal}, replace={ApJ}]
      \step[fieldsource=journal, match={Astronomy and Astrophysics}, replace={A\&A}]
    }
  }
}

\usepackage{here}

\title{
    Forecasting the MeV Gamma-ray Sky: \\
    A Predicted All-Sky Map and a Promising MeV Source Catalog
}

\author{
	\authorstyle{Minami Urushihara\textcolor{GammaDarkGreen}{\textsuperscript{1}}},  
    \authorstyle{Naomi Tsuji\textcolor{GammaDarkGreen} {\textsuperscript{2}}},
    \authorstyle{Yoshiyuki Inoue\textcolor{GammaDarkGreen} {\textsuperscript{3}}},
    \authorstyle{Tsuguo Aramaki\textcolor{GammaDarkGreen} {\textsuperscript{4}}},
    \authorstyle{Charles Lefort\textcolor{GammaDarkGreen} {\textsuperscript{5}}},
    \authorstyle{Michiyasu Nagasawa\textcolor{GammaDarkGreen} {\textsuperscript{1}}},
    \authorstyle{Kanako Narita\textcolor{GammaDarkGreen} {\textsuperscript{2}}},
    \authorstyle{Timothy Wessling-Resnick\textcolor{GammaDarkGreen} {\textsuperscript{4}}},
    \authorstyle{Hiroki Yoneda\textcolor{GammaDarkGreen} {\textsuperscript{6}}}
	\newline\newline
    {\footnotesize
        \textsuperscript{\color{GammaDarkGreen}1}\institution{Kanagawa University},
        \textsuperscript{\color{GammaDarkGreen}2}\institution{University of Tokyo},
        \textsuperscript{\color{GammaDarkGreen}3}\institution{Shibaura Institute of Technology},
        \textsuperscript{\color{GammaDarkGreen}4}\institution{Northeastern University},
        \textsuperscript{\color{GammaDarkGreen}5}\institution{University of Osaka},
        \textsuperscript{\color{GammaDarkGreen}6}\institution{Kyoto University}
    }\\
}

\date{\today}
\newcommand{\website}{\href{https://plan.events.mpg.de/event/543/}{Proceedings of the 9th Heidelberg Gamma-Ray Symposium}} 

\begin{document}
\sansmath\maketitle
\thispagestyle{fancy}

\lettrineabstract{The MeV gamma-ray band remains the least explored window in high-energy astrophysics. With COSI \cite{COSI} scheduled for launch in 2027 and further MeV missions now being proposed \cite{Aramaki2020, berge2025newastrogamnewmev, Caputo_2022}, it is timely to make quantitative predictions of the MeV sky. We built an MeV gamma-ray source catalog from the Swift-BAT and Fermi-LAT catalogs, estimated MeV spectra of both cross-matched and unmatched sources, and constructed forecast all-sky maps. We found that 193 sources are brighter than $10^{-11}$~erg~cm$^{-2}$~s$^{-1}$ in the 1--10~MeV gamma-ray band, about twice as many as in previous cross-match-only study \cite{Tsuji2023ICRC}. They are mostly blazars, with pulsars and binaries also included, and these sources are promising targets for future MeV missions.}

\section{Introduction}
The MeV gamma-ray sky has long remained poorly explored, a situation often called the “MeV gap”.
The Imaging Compton Telescope COMPTEL on board the Compton Gamma-Ray Observatory (CGRO) detected 32 steady sources and 31 gamma-ray bursts during the first five years of observation in the 0.75--30~MeV range \cite{comptel}. 
In contrast, the neighboring energy bands have been well studied: the latest Swift-BAT (14--195~keV) and Fermi-LAT (50~MeV--1~TeV) studies have detected 1888 and 7220 sources, respectively \cite{bat_157m, ballet2026fermilat16yearsourcelist}.
However, only a small fraction of these sources have MeV measurements, and the MeV gamma-ray emission remains largely unexplored.

Starting with COSI (scheduled for launch in 2027) \cite{COSI}, several MeV missions are being planned and developed, such as GRAMS \cite{Aramaki2020}, newASTROGAM \cite{berge2025newastrogamnewmev}, and AMEGO-X \cite{Caputo_2022}.
COSI is expected to reach a sensitivity of $\sim10^{-11}$--$10^{-10}$~erg~cm$^{-2}$~s$^{-1}$, and the subsequent missions aim at $\sim10^{-12}$--$10^{-11}$~erg~cm$^{-2}$~s$^{-1}$.
It is essential to predict which sources they can detect and to sharpen MeV gamma-ray science cases to make the best use of these missions.
Since balloon experiments can observe only a limited region of the sky, our predictions also help to maximize balloon observation strategies.
A previous study \cite{Tsuji2023ICRC} considered only sources detected by both BAT and LAT. 
Here, we extend the analysis to all sources in the BAT and LAT catalogs.

In this proceedings, we present predicted all-sky maps in the MeV gamma-ray band and promising sources for future missions.
Section~\ref{sec:sources} describes the MeV gamma-ray source catalog and its spectral modeling in the MeV gamma-ray band. The forecast all-sky maps are given in Section~\ref{sec:map}. Section~\ref{sec:promisiong} discusses promising sources for future missions.

\begin{figure*}[htbp]
  \centering
  \subfloat{\includegraphics[width=0.49\linewidth]{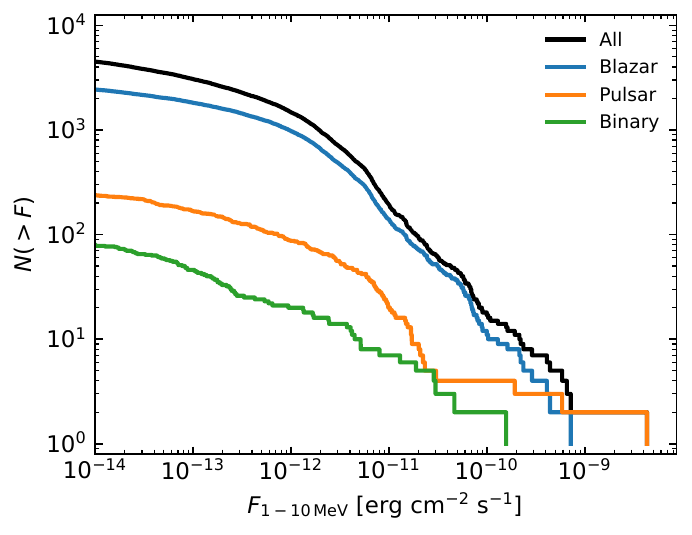}}\hfill
  \subfloat{\includegraphics[width=0.49\linewidth]{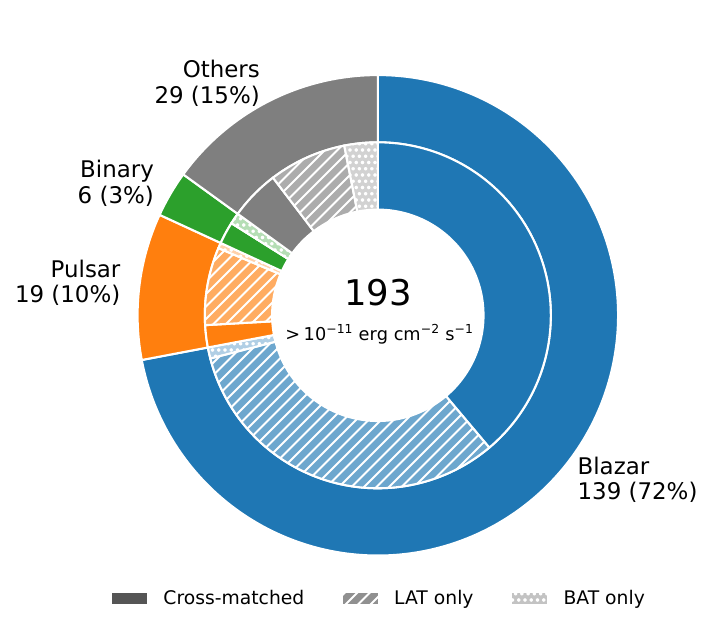}}\hfill
  \caption{Cumulative distribution of the integrated flux in the 1--10~MeV (left), and the breakdown of bright source types exceeding $10^{-11}\ \rm erg\ cm^{-2}\ s^{-1}$ (right). In the inner ring, the darkest, medium hatched, and light dotted shades of each color denote cross-matched, LAT-only, and BAT-only sources, respectively.}
  \label{fig:fluxdist}
\end{figure*}

\section{MeV gamma-ray sources}
\label{sec:sources}
\subsection{MeV gamma-ray source catalog}
We constructed an MeV gamma-ray source catalog using 8919 sources from the Swift-BAT 157-month \cite{bat_157m} catalog (1888 sources) and the Fermi-LAT 4FGL-DR4 catalog \cite{fermi_dr4} (7194 sources).
The catalog consists of AGNs ($58\%$; blazars $45\%$, others $13\%$), pulsars ($4\%$), binaries ($3\%$), unknown sources ($31\%$), and other types ($4\%$; e.g., SNRs and PWNe).
Among them, 163 sources are “cross-matched sources”, confirmed to be detected by both BAT and LAT using the method in \cite{crossmatch}.

\subsection{Spectrum}
We estimated the flux in the MeV gamma-ray range by fitting models to hard X-ray and GeV gamma-ray spectra.
For cross-matched sources, the flux in the MeV gamma-ray band was obtained by interpolating between the X-ray and gamma-ray spectra.
We adopted a log-parabola model as the default when the hard X-rays and GeV gamma rays could be attributed to a single component, such as inverse Compton scattering in FSRQs. 
When a log-parabola model could not adequately fit both bands, we replaced it with a two-component model, which assumes that the hard X-rays and GeV gamma-rays originate from different components.

For BAT sources without LAT counterparts (hereafter, BAT-only sources), the spectrum in the MeV gamma-ray range was estimated by extending the hard X-ray spectrum to higher energies.
A power-law with exponential cutoff (PLEC) model was adopted for Seyfert galaxies and binaries, since a cutoff is expected to be around the sub-MeV range. 
On the other hand, the remaining source types were fitted with a log-parabola model.
For LAT sources without BAT counterparts (hereafter, LAT-only sources), we estimated the spectrum in the MeV gamma-ray range by extrapolating the GeV gamma-ray spectrum to lower energies, adopting the best-fit model of \cite{fermi_dr4} (PLEC, log-parabola, or power law) as the default.
Because BAT-only sources and LAT-only sources were undetected by LAT and BAT, respectively, their spectra are constrained by the sensitivity of the non-detecting instrument. For sources whose best-fit spectra exceeded this constraint, we treated the flux in the MeV gamma-ray band as an upper limit; these sources are excluded from the all-sky maps and from the statistics presented below.

\begin{figure*}[tb]
    \centering
    \includegraphics[width=15cm]{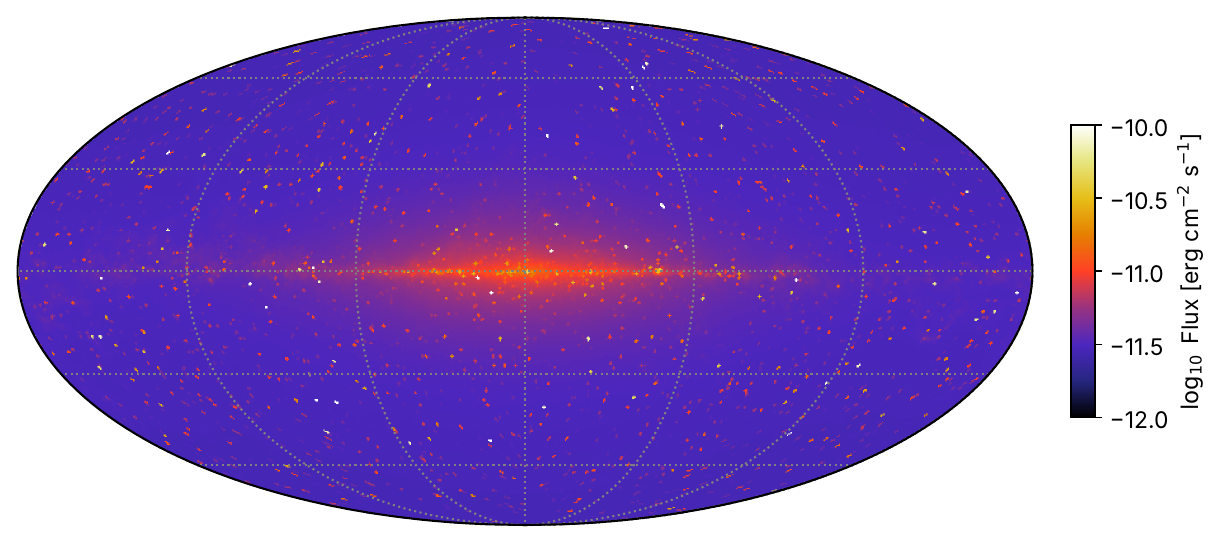}
    \caption{Predicted all-sky map in the 1--10~MeV gamma-ray band, using GDE model of \cite{Ackermann_2012} and CGB model of COMPTEL \cite{Weidenspointner2000}. The map is shown in Galactic coordinates with a pixel size of ${\sim}0.9^\circ$. The color bar shows the flux in the 1--10~MeV band per pixel, ranging from $10^{-12}$ to $10^{-10}$~erg~cm$^{-2}$~s$^{-1}$.}
    \label{fig:allsky}
\end{figure*}

\subsection{Flux in the MeV energy band}
Figure~\ref{fig:fluxdist} shows the cumulative distribution of the integrated flux in the 1--10~MeV band, $F_{\rm MeV}$, and the fractions of the source types with $F_{\rm MeV}>10^{-11}$~erg~cm$^{-2}$~s$^{-1}$, respectively.
We identified 193 bright sources with a flux exceeding $10^{-11}$~erg~cm$^{-2}$~s$^{-1}$.
A previous study \cite{Tsuji2023ICRC}, which targeted only cross-matched sources, found 87 sources; including unmatched sources therefore increases the number by about a factor of two.
The bright sources comprise blazars ($72\%$; FSRQs $53.4\%$, BL~Lac~types $9.3\%$, unclassified blazars $9.3\%$), pulsars ($10\%$), and binaries ($3\%$); the remaining sources ($15\%$) are other types (e.g., Seyfert galaxies and PWNe).
Such bright sources can be good targets for future MeV gamma-ray missions.
Furthermore, approximately 1500 sources are predicted to have 1--10~MeV fluxes above $10^{-12}$~erg~cm$^{-2}$~s$^{-1}$, providing potential targets for missions that reach this sensitivity.

\begin{figure*}[tb]
  \centering
  \subfloat[Blazars]{\includegraphics[width=0.49\linewidth]{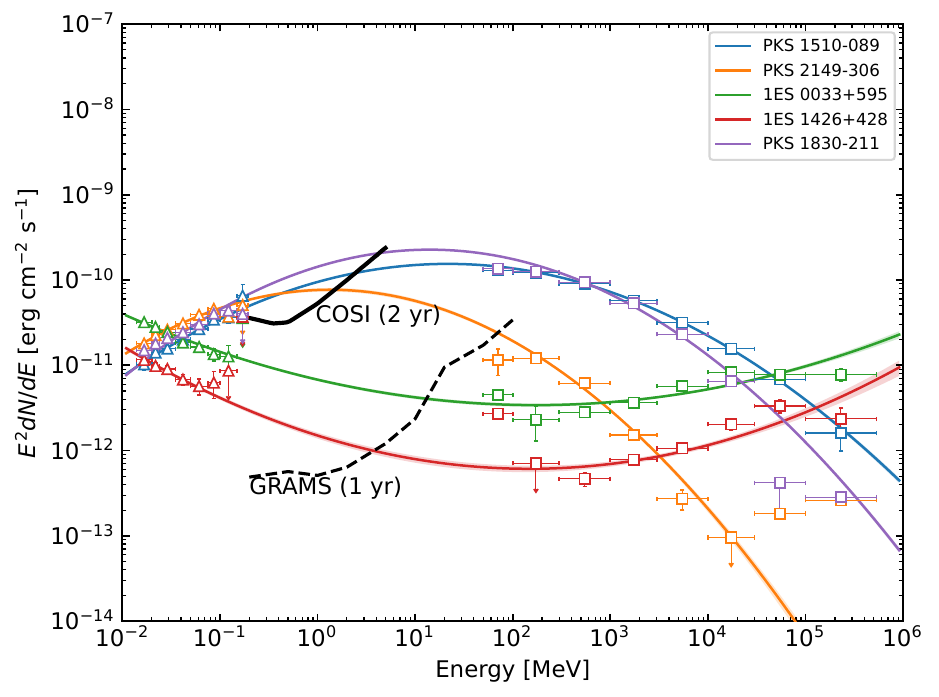}
  \label{fig:promising_blz}}
  \hfill
  \subfloat[Pulsars/PWNe]{\includegraphics[width=0.49\linewidth]{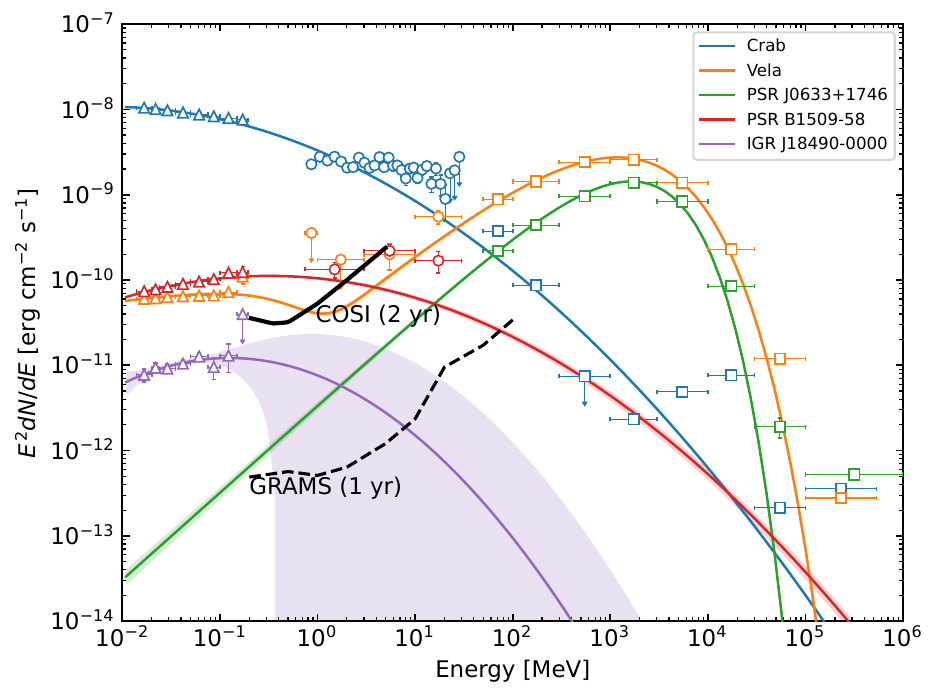}
  \label{fig:promising_psr}}
  \hfill
  \vspace{0.1em}
  \subfloat[Binaries]{\includegraphics[width=0.49\linewidth]{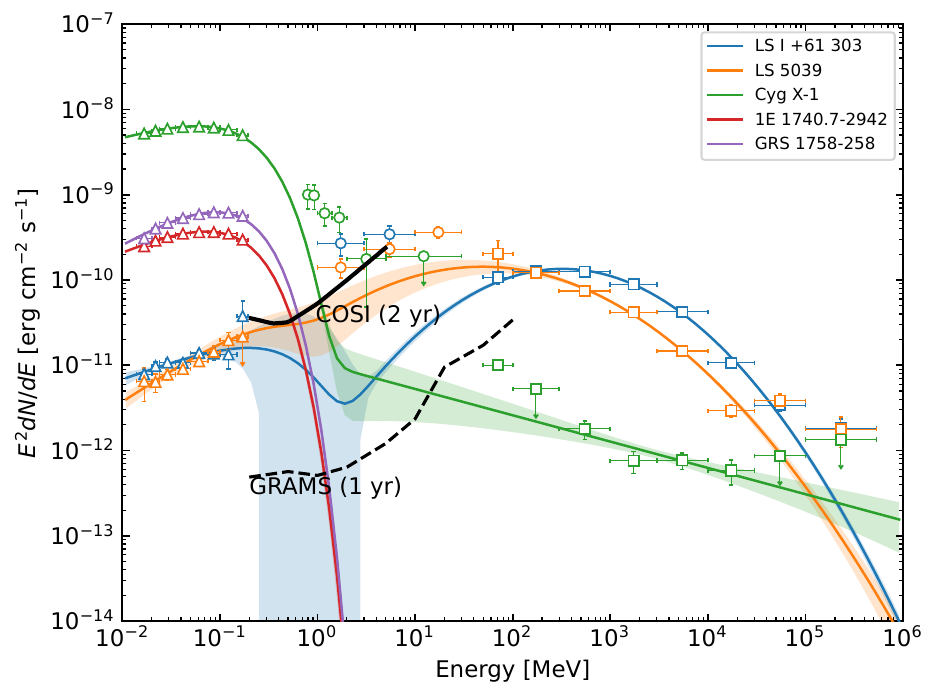}
  \label{fig:promising_bin}}
  \caption{SEDs of promising MeV gamma-ray sources with the COSI (2-year) \cite{COSI} and GRAMS satellite (1-year) \cite{Aramaki2020} sensitivity curves. Triangles, squares, and circles indicate BAT, LAT, and COMPTEL data points, respectively.}
  \label{fig:promising}
\end{figure*}

The statistical uncertainty in the predicted MeV flux is less than 33\% (i.e., the estimated flux is more than three times its statistical uncertainty) for approximately 57\% of the sources exceeding $10^{-11}$~erg~cm$^{-2}$~s$^{-1}$, and for 89\% of the cross-matched ones, whereas it is larger for unmatched sources. 
Additional uncertainties arise from the choice of spectral models. 
This model dependence is not included in the statistical uncertainty and can exceed it for an individual source, even among cross-matched sources.
For unmatched sources, whose MeV fluxes rely on extrapolation, the uncertainty can be similarly large, so the number of sources above $10^{-11}$~erg~cm$^{-2}$~s$^{-1}$ is subject to this uncertainty. 
In particular, sources with a distinct MeV component (e.g., Cyg~X-1, LS~5039, and LS~I~+61~303; Fig.~\ref{fig:promising_bin}) exceed our predictions, which should therefore be regarded as conservative.

\section{MeV gamma-ray all-sky map}
\label{sec:map}
Figure~\ref{fig:allsky} shows an example of the 1--10~MeV all-sky maps.
It was created by combining the source fluxes, the Galactic Diffuse Emission (GDE), and the Cosmic Gamma-ray Background (CGB).
We employed GDE and CGB models in the MeV gamma-ray range made by \cite{Tsuji2023Galactic}.
For the GDE, the $^{\rm S}{S}\,{}^{\rm Z}4\,{}^{\rm R}20\,{}^{\rm T}150\,{}^{\rm C}5$\footnote{This model assumes SNRs as the cosmic-ray (CR) sources, a cylindrical CR confinement region with a height of $z_h=4~\rm kpc$ and a radius of $R_h=20~\rm kpc$, a spin temperature of $T_s=150~\rm K$ for $\rm H_I$, and a dust-based correction of the gas column density up to $E(B-V)=5~\rm mag$ \cite{Ackermann_2012}.} model of \cite{Ackermann_2012} and the DRE and DRELowV models of \cite{Orlando_2018} were adopted.
These models were constructed to be consistent with GeV gamma-ray data by Fermi-LAT and cosmic-ray data. 
The MeV gamma-ray fluxes estimated by the three models differ by a factor of a few, owing to the amount of sub-GeV electrons.

The CGB was measured by COMPTEL in the 0.8--30~MeV range \cite{Weidenspointner2000} and the Gamma-Ray Spectrometer (GRS) on board the Solar Maximum Mission (SMM) in the 0.3--8~MeV range \cite{Watanabe2000}. 
The SMM estimate is lower than that of COMPTEL by a factor of ${\sim}1.8$ in the 1--10~MeV band.
It should be noted that, in this work, the CGB is assumed to have an isotropic spatial distribution, and the SMM model in the 1--10~MeV band is extrapolated outside of measured energy bands.
In the all-sky maps, we subtracted the total flux of point sources in $|b|>30^\circ$ from the CGB flux in the 1--10~MeV band, because the observed CGB includes the flux of point sources at high Galactic latitudes.
The subtracted amount corresponds to ${\sim}9\%$ and ${\sim}16\%$ of the COMPTEL and SMM models, respectively.

The fractions of the emission components to the total flux of the MeV all-sky maps are estimated to be ${\rm sources:GDE:CGB}\simeq1:2:7$.
The CGB is the main component at high Galactic latitudes, while the GDE contribution becomes larger toward the Galactic center. 
Among the sources, blazars dominate over the whole sky. 
Galactic sources (e.g., pulsars and binaries) and blazars are comparable in the direction of the inner Galactic plane, whereas the blazar fraction increases toward higher latitudes, accounting for more than 90\% of the source emission at $|b|>30^\circ$.

\section{Promising sources for future MeV missions}
\label{sec:promisiong}
Figure~\ref{fig:promising} shows the SEDs of representative sources that are promising targets for future missions, together with the 2-year sensitivity of COSI \cite{COSI} and the 1-year sensitivity of GRAMS satellite \cite{Aramaki2020}.
COSI and GRAMS aim for a sensitivity of a few~$\times10^{-11}$--$10^{-10}$$\ {\rm erg\ cm^{-2}\ s^{-1}} $ in the 0.2--5~MeV band and $10^{-12}$--$10^{-11} \ {\rm erg\ cm^{-2}\ s^{-1}}$ in the 0.2--100~MeV band, respectively, with sensitivity generally improving toward lower energies \cite{COSI, Aramaki2020}.

Among blazars, COSI may detect FSRQs whose inverse Compton peak lies in the MeV gamma-ray band, such as PKS~1510-089, PKS~2149-306, and PKS~1830-211.
With its higher sensitivity, GRAMS may also capture the transition from synchrotron to inverse Compton emission in BL~Lac~types, such as 1ES~0033+595 and 1ES~1426+428.
For pulsars, MeV gamma-ray observations can probe non-thermal radiation mechanisms and particle acceleration in pulsar magnetospheres.
They can trace the onset of the emission in GeV-peaking pulsars, such as PSR~J0633+1746 and the Vela pulsar.
New MeV-peaking pulsars like PSR~B1509-58 may also be detected; IGR~J18490-0000, for which no MeV emission has been observed so far, is a possible example.
In binaries, hard tails extending into the MeV gamma-ray band have been observed in sources such as Cyg~X-1 \cite{McConnell2000}, 1E~1740.7-2942, and GRS~1758-258 \cite{Rodi2025}.
However, the mechanism of this hard MeV gamma-ray emission is still poorly understood.
Future MeV missions may provide new insights into whether the spectra exhibit cutoffs or continue as hard MeV gamma-ray emission, and reveal its origin.
Furthermore, in gamma-ray binaries such as LS~5039 and LS~I~+61~303, the MeV gamma-ray flux is brighter than the extrapolation of the hard X-ray spectrum, suggesting an origin different from that of the hard X-rays \cite{Yoneda2021}.

The origin of the MeV gamma-ray emission in these systems remains unclear due to a lack of MeV gamma-ray observations, and COSI and GRAMS, as well as newASTROGAM and AMEGO-X, are expected to improve this situation.

\section{Summary}
We built an MeV gamma-ray source catalog from the Swift-BAT and Fermi-LAT catalogs, estimated the spectra of both cross-matched and unmatched sources in the MeV gamma-ray band, and constructed the predicted MeV gamma-ray all-sky maps by combining the point sources with the GDE and CGB. The all-sky in the MeV gamma-ray band is dominated by blazars among point sources, and by the CGB at high Galactic latitudes.

We identified 193 bright sources exceeding $10^{-11}$~erg~cm$^{-2}$~s$^{-1}$, about twice as many as in the previous study \cite{Tsuji2023ICRC} that considered only cross-matched sources. The brightest of these sources are within reach of COSI, and the full sample is a promising target list for missions with GRAMS-class sensitivity. Measuring their MeV gamma-ray emission will help clarify the physics of blazar jets, pulsar radiation mechanisms, and the origin of the non-thermal emission from binaries.

\section*{Acknowledgements}
This work is supported by the Japan Society for the Promotion of Science (JSPS) KAKENHI grant Nos. JP22K14064, JP24K00643, and JP26H00820.
M.U. also acknowledges travel support from Kanagawa University.

\printbibliography[title={References}]

\end{document}